\documentclass[11pt]{article}

\usepackage[T1]{fontenc}
\usepackage{lmodern}
\usepackage[margin=1in]{geometry}
\usepackage{amsmath,amssymb,amsthm,mathtools}
\usepackage{graphicx}
\usepackage{float}
\usepackage{booktabs}
\usepackage{enumitem}
\usepackage{microtype}
\usepackage[numbers,sort]{natbib}
\usepackage[
  colorlinks=true,
  linkcolor=blue,
  citecolor=blue,
  urlcolor=blue
]{hyperref}

\newcommand{\doi}[1]{doi: \href{https://doi.org/#1}{\nolinkurl{#1}}}

\allowdisplaybreaks

\newtheorem{theorem}{Theorem}
\newtheorem{lemma}[theorem]{Lemma}
\newtheorem{proposition}[theorem]{Proposition}
\newtheorem{corollary}[theorem]{Corollary}

\theoremstyle{definition}
\newtheorem{definition}[theorem]{Definition}
\newtheorem{remark}[theorem]{Remark}

\newcommand{\R}{\mathcal R}
\newcommand{\Rel}{\mathcal R_{\mathrm{el}}}
\newcommand{\Kadm}{\mathcal K_{\mathrm{adm}}}
\newcommand{\Cadm}{\mathcal C_{\mathrm{adm}}}
\newcommand{\linkprec}{\prec^{\ast}}
\newcommand{\Min}{\operatorname{Min}}
\newcommand{\Esp}{E_{\mathrm{sp}}}
\newcommand{\Ecaus}{E_{\mathrm{caus}}}

\title{Causal set reconstruction of fixed and variable volume\\
CDT-like cylinders in $1+1$ dimensions}
\author{%
Chase Martin\thanks{Email: \href{mailto:Chase_Martin2@baylor.edu}{\texttt{Chase\_Martin2@baylor.edu}}}%
\quad
Gerald Cleaver\thanks{Email: \href{mailto:Gerald_Cleaver@baylor.edu}{\texttt{Gerald\_Cleaver@baylor.edu}}}\\[0.6em]
{\normalsize Department of Physics and Astronomy}\\
{\normalsize Early Universe Cosmology and Strings Group (EUCOS), CASPER}\\
{\normalsize Baylor University, Waco, Texas, USA}%
}
\date{December 17, 2026}

\hypersetup{
  pdftitle={Causal set reconstruction of fixed and variable volume CDT-like cylinders in 1+1 dimensions},
  pdfauthor={Chase Martin and Gerald Cleaver},
  pdfsubject={Causal set reconstruction of layered CDT-like simplicial cylinders},
  pdfkeywords={causal set theory, causal dynamical triangulations, simplicial reconstruction, discrete quantum gravity}
}

\begin{document}
\maketitle

\begin{abstract}
We study how much of a spacetime triangulation is determined by the causal order of its vertices. For a family of layered CDT-like cylinders in $1+1$ dimensions, we give an explicit construction that recovers the spatial slices, all edges, and all triangular faces from this order. The cylinders are assembled from three prescribed strip types that keep the number of vertices on a spatial slice fixed or change it by one. Adjacent strips are joined along matching boundary cycles. The reconstruction identifies the layers and causal links, then uses relations between neighboring layers to recover spatial edges and faces. At a change of spatial volume, link counts resolve the ambiguity in the local spatial connections. We prove exact recovery up to a simplicial isomorphism preserving the layers and causal directions. The construction respects order isomorphisms, so the result is independent of vertex labels. We derive simplex counts for each allowed volume profile and examine examples in which the local reconstruction or boundary compatibility conditions fail.
\end{abstract}

\tableofcontents

\section{Introduction}

A causal order records which vertices are joined by a future directed path. A spacetime triangulation also specifies spatial edges and higher dimensional simplices. We ask when these incidence data can be recovered from the order.

In causal set theory (CST), spacetime is represented by a locally finite partial order, with element number supplying a discrete measure of spacetime volume~\cite{BombelliLeeMeyerSorkin1987,Sorkin2003,Surya2019}. Causal dynamical triangulations (CDT) use simplicial histories with causal restrictions and gravitational path integral weights~\cite{AmbjornLoll1998,Loll2020}. The reconstruction problem arises when the vertices of a layered triangulation are retained together with the causal order generated by its interslice edges.

Reconstruction of spatial information from causal order has several precedents. Major, Rideout, and Surya used thickened antichains and their shadows to obtain topological information, including continuum homology under specified approximation conditions and stable homology diagnostics~\cite{MajorRideoutSurya2006,MajorRideoutSurya2007,MajorRideoutSurya2009}. Their tower of crowns provides a direct predecessor for the fixed volume case: its causal links coincide with those of our neutral strips, and the dual of the first shadow nerve recovers cyclic spatial adjacency~\cite[Sec.~4.2]{MajorRideoutSurya2009}.

Spatial distance estimators based on causal relations and their overlaps have been developed by Rideout and Wallden, Eichhorn, Surya, and Versteegen, and Bogu\~n\'a and Krioukov~\cite{RideoutWallden2009,EichhornSuryaVersteegen2019,BogunaKrioukov2024}. Kher, Mandyam, and Surya extend this direction to estimators for induced spatial distance, volume, and curvature in continuum-like causal sets~\cite{KherMandyamSurya2026}. Braun proves a probabilistic reconstruction theorem for globally hyperbolic smooth spacetimes of fixed dimension $d\geq3$ and fixed finite total volume. Their smooth isometry class is determined by the laws of chronological adjacency matrices for independent samples of every finite size from the normalized volume measure~\cite[Thm.~1.4]{Braun2026}.

Two-dimensional causal triangulations also admit a correspondence with rooted plane trees~\cite{DurhuusJonssonWheater2010}. Wheater and Xavier use the correspondence for marked triangulations and extend it to labelled trees carrying hard-dimer information~\cite[Sec.~4]{WheaterXavier2022}. The tree representation retains its planar ordering and marking conventions. We take the vertex set and its abstract causal order as input. We extend the neutral spatial reconstruction to the prescribed expansion and contraction strips, recover their triangular faces, and prove exact reconstruction for compatible finite stacks. The target is the simplicial incidence data of the canonical strip types and gluings defined below. The proof reconstructs individual edges and faces and then checks their compatibility under gluing.

Every spatial slice in our family is a cycle graph. The allowed transitions between spatial cycles are
\[
C_m\longrightarrow C_m,
\qquad
C_m\longrightarrow C_{m+1},
\qquad
C_{m+1}\longrightarrow C_m,
\qquad m\geq3.
\]
For each pair of sizes, Section~\ref{sec:strips} specifies a canonical strip. Its edge and face lists are part of the definition. The term \emph{CDT-like} refers to the cyclic spatial slices, directed edges between adjacent slices, and triangular faces of type $(1,2)$ or $(2,1)$~\cite{AmbjornLoll1998,Loll2020}. The reconstruction concerns these combinatorial data; a metric and dynamical weights would be additional structure.

The local issue occurs at a change of spatial volume. In a neutral strip, the immediate successors of each lower vertex form a pair and determine one upper spatial edge. An expansion produces an exceptional set of three successors. The corresponding spatial piece is a path. Joining every pair would add an endpoint edge and an extra triangular face. Its center is already distinguished by the causal order: it has one predecessor, while each endpoint has two. Time reversal gives the contraction rule.

Let $\Pi$ denote projection to causal order and $\R$ the reconstruction defined below. For a stack $K$ assembled from the canonical strips along matching boundary cycles, we prove
\[
\R(\Pi(K))\cong K.
\]
The isomorphism preserves the spatial layers, directed causal edges, spatial edges, and triangular faces. The construction also preserves order isomorphisms, so the projected order determines the layered simplicial isomorphism class. Constant spatial volume and monotone growth by one vertex per slice are special cases.

The proof begins with one strip. Poset height identifies its two layers, links recover its causal edges, and immediate shadows determine the boundary cycles. A face is then specified by a recovered spatial edge and a common linked vertex on the opposite layer. In a stack, the same argument applies to each adjacent pair of layers. The boundary identifications ensure that the reconstructed cycles agree on every shared slice.

\section{Order, layers, and simplicial data}
\label{sec:prelim}

\subsection{Finite causal sets}

\begin{definition}[Finite causal set]
A finite causal set is a finite set $C$ equipped with an irreflexive and transitive relation $\prec$. For $x\prec y$, define the open order interval
\[
I(x,y)=\{z\in C:x\prec z\prec y\}.
\]
\end{definition}

Local finiteness is automatic for finite $C$. We use a strict order throughout; adjoining equality gives the reflexive convention~\cite{BombelliLeeMeyerSorkin1987,Sorkin2003,Surya2019}.

\begin{definition}[Antichain and minimal elements]
An antichain is a subset whose distinct elements are pairwise incomparable. The minimal elements of $C$ form the set
\[
\Min(C)=\{x\in C:\{y\in C:y\prec x\}=\varnothing\}.
\]
\end{definition}

\begin{definition}[Link]
For $x,y\in C$, write
\[
x\linkprec y
\]
when $x\prec y$ and $I(x,y)=\varnothing$. Such a pair is a causal set link, equivalently a covering relation in the underlying poset.
\end{definition}

\begin{definition}[Order isomorphism]
An order isomorphism from $(C,\prec_C)$ to $(C',\prec_{C'})$ is a bijection $f:C\to C'$ such that
\[
x\prec_C y
\quad\Longleftrightarrow\quad
f(x)\prec_{C'}f(y).
\]
We write $C\cong_{\mathrm{ord}}C'$.
\end{definition}

\subsection{Height and recovered layers}

\begin{definition}[Height from the minimal layer]
Let $(C,\prec)$ be a finite causal set. For $x\in C$, set
\[
\tau_C(x)=
\max\left\{
 r:
 x_0\linkprec x_1\linkprec\cdots\linkprec x_r=x,
 \quad x_0\in\Min(C)
\right\}.
\]
\end{definition}

A maximal chain ending at $x$ begins at a minimal element and is saturated, so every step is a link. Finiteness makes the maximum well defined.

For the projected cylinders considered below, every link raises the spatial layer index by one, and each vertex can be reached from the initial layer. Consequently the level sets of $\tau_C$ recover the spatial slices. The layer recovery lemma in Section~\ref{sec:global} proves this statement for the specified family.

\begin{figure}[H]
\centering
\includegraphics[width=0.78\linewidth]{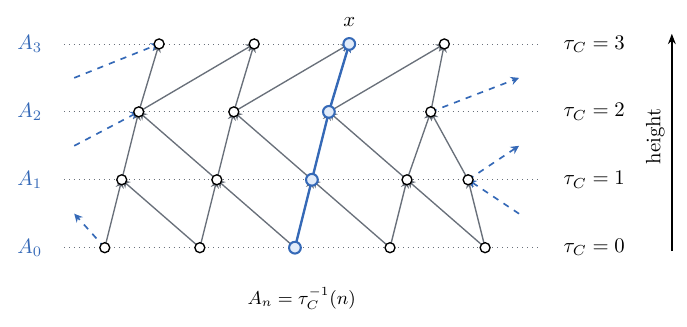}
\caption{\textit{Recovery of spatial layers from causal set height.} The height $\tau_C(x)$ is the maximum number of links in a chain from the minimal layer to $x$. For the displayed stack, its level sets $A_n=\tau_C^{-1}(n)$ recover the spatial slices. Dashed continuations represent periodic causal links across the cut. The highlighted link chain from $A_0$ to $x\in A_3$ has length three, so $\tau_C(x)=3$. In the projected cylinder family, every link raises the layer index by one.}
\label{fig:layer-height}
\end{figure}

\subsection{Layered causal simplicial complexes}

\begin{definition}[Layered causal simplicial complex]
A layered causal simplicial complex consists of a finite two dimensional simplicial complex $K$, a layer map
\[
\lambda:V(K)\longrightarrow\{0,\ldots,N\},
\]
and a partition of its edge set into spatial edges and directed causal edges with the following properties:
\begin{enumerate}[label=(\roman*)]
\item each spatial edge joins vertices in one layer;
\item each directed causal edge joins adjacent layers and raises $\lambda$ by one;
\item each triangular face has type $(1,2)$ or $(2,1)$ according to the numbers of its vertices in the lower and upper layers.
\end{enumerate}
\end{definition}

\begin{definition}[Layered causal simplicial isomorphism]
A layered causal simplicial isomorphism $\varphi:K\to K'$ is a vertex bijection that preserves the layer map and carries the spatial edge set, the directed causal edge set, and the triangular face set onto the corresponding sets of $K'$. We write $K\cong K'$.
\end{definition}

The projection uses the causal precedence relation defined by directed link paths in two dimensional CDT~\cite[Sec.~2]{AmbjornLoll1998}.

\begin{definition}[Projection]
\label{def:projection}
For a layered causal simplicial complex $K$, define
\[
\Pi(K)=(V(K),\prec_K),
\]
where $x\prec_K y$ exactly when a nonempty future directed path of causal edges runs from $x$ to $y$ in $K$.
\end{definition}

\begin{lemma}[Projection is a finite causal set]
For every layered causal simplicial complex $K$, the relation $\prec_K$ is a strict partial order. Hence $\Pi(K)$ is a finite causal set.
\end{lemma}

\begin{proof}
Concatenating directed paths gives transitivity. A nonempty directed path strictly increases the layer index, which gives irreflexivity. The vertex set is finite, so the order is locally finite.
\end{proof}

The geometric realization of $K$ is denoted by $|K|$. We use
\[
\Esp(K),
\qquad
\Ecaus(K),
\qquad
\mathcal T(K)
\]
for the spatial edge set, the directed causal edge set, and the triangular face set.

\begin{figure}[H]
\centering
\includegraphics[width=0.62\linewidth]{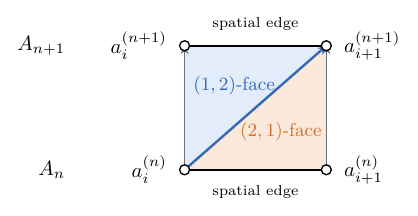}
\caption{\textit{Local CDT-like cell between adjacent spatial layers.} The lower vertices lie in $A_n$, and the upper vertices lie in $A_{n+1}$. Spatial edges join neighboring vertices within each layer, while directed causal edges connect the two layers. The diagonal causal edge divides the quadrilateral into one face of type $(1,2)$ and one of type $(2,1)$. Repeating this cell cyclically produces the neutral elementary strip.}
\label{fig:local-cell}
\end{figure}

\subsection{Immediate shadows}

Let $A$ and $B$ be adjacent recovered layers, with $A$ below $B$.

\begin{definition}[Immediate future and past shadows]
For $a\in A$ and $b\in B$, define
\[
F_B(a)=\{b'\in B:a\linkprec b'\},
\qquad
P_A(b)=\{a'\in A:a'\linkprec b\}.
\]
The first set is the immediate future shadow of $a$ on $B$, and the second is the immediate past shadow of $b$ on $A$.
\end{definition}

The cardinalities $|F_B(a)|$ and $|P_A(b)|$ are the link degrees relative to the opposite layer. Two vertices of $A$ have a common future witness when both belong to $P_A(b)$ for some $b\in B$; the time reversed statement applies on $B$. The shadows used here contain immediate neighbors on adjacent layers. Thickened antichain constructions use larger causal neighborhoods and recover topological information through an associated nerve~\cite{MajorRideoutSurya2007,MajorRideoutSurya2009}. For the nerve construction and its topological interpretation, see Ref.~\cite[Sec.~III.2]{EdelsbrunnerHarer2010}.

\section{Elementary CDT-like strips}
\label{sec:strips}

Throughout this section, $m\geq3$. An elementary strip consists of two cyclic spatial boundaries joined by directed causal edges and triangular faces. We write $S_{p,q}$ when the lower boundary has $p$ vertices and the upper boundary has $q$. The three canonical models are
\[
S_{m,m},
\qquad
S_{m,m+1},
\qquad
S_{m+1,m}.
\]
They represent neutral, expansion, and contraction steps. Any layered causal simplicial complex isomorphic to one of these canonical models is also called an elementary strip. Cyclic relabeling moves the distinguished volume changing location around the spatial circle.

For a strip $S$, let $\partial_-S$ and $\partial_+S$ denote the lower and upper boundary cycles. When their vertex sets are $A$ and $B$, write $E_A(S)$ and $E_B(S)$ for the corresponding boundary edge sets.

\subsection{Neutral strip}

Let
\[
A=\{a_1,\ldots,a_m\},
\qquad
B=\{b_1,\ldots,b_m\},
\]
with cyclic conventions $a_{m+1}=a_1$ and $b_{m+1}=b_1$. The spatial edges are
\[
\{a_i,a_{i+1}\},
\qquad
\{b_i,b_{i+1}\},
\qquad i=1,\ldots,m.
\]
The directed causal edges are
\[
a_i\longrightarrow b_i,
\qquad
a_i\longrightarrow b_{i+1},
\qquad i=1,\ldots,m.
\]
The face set consists of
\[
\{a_i,b_i,b_{i+1}\},
\qquad
\{a_i,a_{i+1},b_{i+1}\},
\qquad i=1,\ldots,m.
\]

\begin{figure}[H]
\centering
\includegraphics[width=0.82\linewidth]{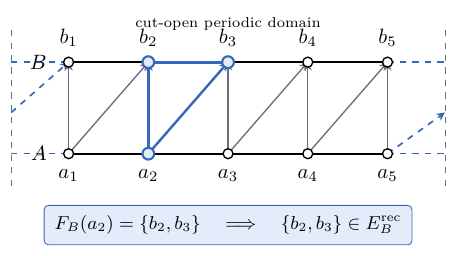}
\caption{\textit{Two element shadow reconstruction in a neutral strip.} The neutral strip $S_{5,5}$ is shown in a cut open periodic fundamental domain; dashed pieces are identified across the cut. The highlighted links give $F_B(a_2)=\{b_2,b_3\}$. Since this shadow contains exactly two vertices, the reconstruction rule inserts the upper spatial edge $\{b_2,b_3\}$. Cyclic repetition recovers the complete upper spatial cycle.}
\label{fig:neutral-strip}
\end{figure}

\subsection{Expansion strip}

Let
\[
A=\{a_1,\ldots,a_m\},
\qquad
B=\{b_1,\ldots,b_{m+1}\},
\]
with $a_{m+1}=a_1$ and $b_{m+2}=b_1$. The boundary edge sets are
\[
E_A=\bigl\{\{a_i,a_{i+1}\}:i=1,\ldots,m\bigr\},
\qquad
E_B=\bigl\{\{b_j,b_{j+1}\}:j=1,\ldots,m+1\bigr\}.
\]
The directed causal edges are
\[
a_i\longrightarrow b_i,
\qquad
a_i\longrightarrow b_{i+1},
\qquad i=1,\ldots,m,
\]
along with the additional edge
\[
a_1\longrightarrow b_{m+1}.
\]
The faces are
\[
\{a_i,b_i,b_{i+1}\},
\qquad
\{a_i,a_{i+1},b_{i+1}\},
\qquad i=1,\ldots,m,
\]
and
\[
\{a_1,b_{m+1},b_1\}.
\]
The distinguished lower vertex has future shadow
\[
F_B(a_1)=\{b_{m+1},b_1,b_2\}.
\]
The three upper vertices have immediate past degrees
\[
|P_A(b_{m+1})|=2,
\qquad
|P_A(b_1)|=1,
\qquad
|P_A(b_2)|=2.
\]
The vertex $b_1$ is the newly inserted upper vertex.

\subsection{Contraction strip}

Time reversal gives the contraction model. Let
\[
A=\{a_1,\ldots,a_{m+1}\},
\qquad
B=\{b_1,\ldots,b_m\},
\]
with $a_{m+2}=a_1$ and $b_{m+1}=b_1$. The boundary edge sets are
\[
E_A=\bigl\{\{a_i,a_{i+1}\}:i=1,\ldots,m+1\bigr\},
\qquad
E_B=\bigl\{\{b_j,b_{j+1}\}:j=1,\ldots,m\bigr\}.
\]
The directed causal edges are
\[
a_i\longrightarrow b_i,
\qquad
a_{i+1}\longrightarrow b_i,
\qquad i=1,\ldots,m,
\]
together with
\[
a_{m+1}\longrightarrow b_1.
\]
The face set is
\[
\{a_{i+1},b_i,b_{i+1}\},
\qquad
\{a_i,a_{i+1},b_i\},
\qquad i=1,\ldots,m,
\]
with cyclic indexing on $B$, together with
\[
\{a_{m+1},a_1,b_1\}.
\]
The distinguished upper vertex has past shadow
\[
P_A(b_1)=\{a_{m+1},a_1,a_2\}.
\]
The relative future degrees are
\[
|F_B(a_{m+1})|=2,
\qquad
|F_B(a_1)|=1,
\qquad
|F_B(a_2)|=2.
\]
Here $a_1$ is the lower vertex removed by the contraction.

\begin{figure}[H]
\centering
\includegraphics[width=\linewidth]{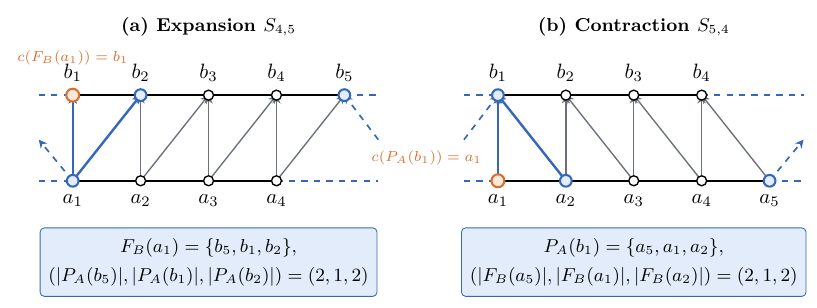}
\caption{\textit{Canonical one vertex expansion and contraction strips.} In the expansion strip $S_{4,5}$, the exceptional future shadow is $F_B(a_1)=\{b_5,b_1,b_2\}$, with opposite direction degrees $(2,1,2)$. The degree one vertex $b_1$, highlighted in orange, is the inserted upper vertex. In the contraction strip $S_{5,4}$, the time reversed pattern gives $P_A(b_1)=\{a_5,a_1,a_2\}$ with the same degree pattern; the degree one vertex $a_1$ is removed by the contraction.}
\label{fig:volume-change-strips}
\end{figure}

\subsection{Combinatorial counts and topology}

For a triangulated CDT strip with spatial boundary lengths $p$ and $q$, the triangle count is $p+q$~\cite[Sec.~2]{AmbjornLoll1998}. The following formulas specialize this count to the canonical strips and record their remaining simplices.

\begin{proposition}[Elementary strip counts]
The neutral strip satisfies
\[
|V(S_{m,m})|=2m,
\quad
|\Esp(S_{m,m})|=2m,
\quad
|\Ecaus(S_{m,m})|=2m,
\quad
|\mathcal T(S_{m,m})|=2m.
\]
For expansion and contraction,
\[
|V(S_{m,m+1})|=|V(S_{m+1,m})|=2m+1,
\]
\[
|\Esp(S_{m,m+1})|=|\Esp(S_{m+1,m})|=2m+1,
\]
\[
|\Ecaus(S_{m,m+1})|=|\Ecaus(S_{m+1,m})|=2m+1,
\]
and
\[
|\mathcal T(S_{m,m+1})|=|\mathcal T(S_{m+1,m})|=2m+1.
\]
Every elementary strip has Euler characteristic zero.
\end{proposition}

\begin{proof}
The neutral strip has $m$ vertices and $m$ spatial edges on each boundary. Each lower vertex has two directed causal edges, and each cyclic index contributes one face of each CDT type. Hence the neutral counts have the stated values. An expansion adds one upper vertex, one upper edge, one causal edge, and one face. Time reversal gives the same count for a contraction. Substitution in
\[
\chi=|V|-|\Esp|-|\Ecaus|+|\mathcal T|
\]
gives $\chi=0$ in all three cases.
\end{proof}

\begin{proposition}[Elementary strip topology]
The geometric realization of every elementary strip is homeomorphic to an annulus:
\[
|S|\cong S^1\times[0,1].
\]
\end{proposition}

\begin{proof}
In $S_{m,m}$, the four vertices
\[
a_i,
\quad a_{i+1},
\quad b_{i+1},
\quad b_i
\]
bound a quadrilateral divided by the causal edge $\{a_i,b_{i+1}\}$. The $m$ quadrilaterals meet cyclically along their vertical sides and form a triangulated annulus with boundary cycles $A$ and $B$.

Start with $S_{m,m}$ and label its upper boundary vertices $c_1,\ldots,c_m$. Subdivide the boundary edge $\{c_1,c_2\}$ by a new vertex $b_1$, identify
\[
c_1=b_{m+1},
\qquad
c_i=b_i\quad (i=2,\ldots,m),
\]
and replace the incident face $\{a_1,c_1,c_2\}$ by
\[
\{a_1,b_{m+1},b_1\},
\qquad
\{a_1,b_1,b_2\}.
\]
The resulting edge and face lists are exactly those of $S_{m,m+1}$. This is the stellar subdivision of the boundary edge $\{c_1,c_2\}$ and its incident face~\cite[Sec.~3]{Lickorish1999}. Placing $b_1$ in the interior of that edge divides the original triangle into two triangles with the same union, so the realization remains an annulus. Time reversal gives the contraction case.
\end{proof}

\subsection{Projection and locality on adjacent layers}

For an elementary strip $S$, Definition~\ref{def:projection} gives the projected causal set $\Pi(S)=(V(S),\prec_S)$.

\begin{lemma}[Locality on adjacent layers]
Let $A=\partial_-S$ and $B=\partial_+S$. For $a\in A$ and $b\in B$,
\[
a\prec_S b
\quad\Longleftrightarrow\quad
a\linkprec b
\quad\Longleftrightarrow\quad
a\longrightarrow b
\text{ is a directed causal edge of }S.
\]
\end{lemma}

\begin{proof}
A directed causal edge produces an order relation. Its endpoints lie in the only two layers of $S$, so the open interval between them is empty and the relation is a link.

Conversely, every path from $A$ to $B$ raises the layer number from zero to one. Each causal edge raises it by one, so such a path has one edge. The relation $a\prec_S b$ comes from the listed edge $a\to b$.
\end{proof}

\section{The obstruction at a volume changing step}
\label{sec:obstruction}

For the neutral strip,
\[
F_B(a_i)=\{b_i,b_{i+1}\},
\qquad
P_A(b_{i+1})=\{a_i,a_{i+1}\}.
\]
Each shadow has two vertices and identifies one edge of the corresponding spatial cycle.

Expansion changes this local pattern. The distinguished shadow is
\[
F_B(a_1)=\{b_{m+1},b_1,b_2\}.
\]
The complete graph on these three vertices contains the boundary edges
\[
\{b_{m+1},b_1\},
\qquad
\{b_1,b_2\},
\]
and the additional endpoint edge
\[
\{b_{m+1},b_2\}.
\]
Combining the endpoint edge with the two causal links from $a_1$ creates the extra face
\[
\{a_1,b_{m+1},b_2\}.
\]
The contraction case is the time reverse.

The opposite direction degrees identify the middle of the required path. In the expansion shadow, $b_1$ has one immediate predecessor, while the two endpoints have two. In the contraction shadow, $a_1$ is the unique vertex with one immediate successor. This $(2,1,2)$ pattern gives the interval rule used below.

\begin{figure}[H]
\centering
\includegraphics[width=\linewidth]{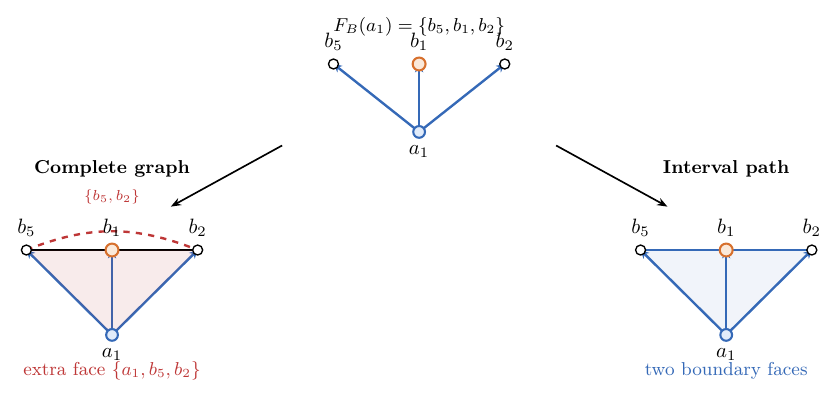}
\caption{\textit{Failure of complete graph reconstruction for a three element shadow.} Treating $F_B(a_1)=\{b_5,b_1,b_2\}$ as a complete graph inserts the spurious endpoint edge $\{b_5,b_2\}$ and the extra face $\{a_1,b_5,b_2\}$. The path rule identifies $b_1$ as the center and recovers the edges $\{b_5,b_1\}$ and $\{b_1,b_2\}$, together with their two incident faces.}
\label{fig:complete-graph-failure}
\end{figure}

\section{Reconstruction from immediate shadows}
\label{sec:interval-rule}

\subsection{Controlled three element shadows}

\begin{definition}[Controlled future shadow]
A future shadow $U=F_B(a)$ is controlled when $|U|=3$ and there is a unique vertex $c(U)\in U$ with
\[
|P_A(c(U))|=1,
\]
and the remaining two vertices satisfy
\[
|P_A(b)|=2
\qquad
\text{for every }b\in U\setminus\{c(U)\}.
\]
The vertex $c(U)$ is the center of $U$.
\end{definition}

\begin{definition}[Controlled past shadow]
A past shadow $U=P_A(b)$ is controlled when $|U|=3$ and there is a unique vertex $c(U)\in U$ with
\[
|F_B(c(U))|=1,
\]
and
\[
|F_B(a)|=2
\qquad
\text{for every }a\in U\setminus\{c(U)\}.
\]
The vertex $c(U)$ is the center of $U$.
\end{definition}

In either case, the other two vertices form an unordered endpoint pair. Interchanging them leaves the associated two edge path unchanged.

\begin{lemma}[Order invariance of controlled shadows]
Let $f:C\to C'$ be an order isomorphism between two layer causal sets, with $f(A)=A'$ and $f(B)=B'$. Then
\[
f(F_B(a))=F_{B'}(f(a)),
\qquad
f(P_A(b))=P_{A'}(f(b)).
\]
Moreover, for every controlled future or past shadow $U$, the image $f(U)$ is controlled and
\[
f(c(U))=c(f(U)).
\]
\end{lemma}

\begin{proof}
For any $x\prec y$, the map $f$ restricts to a bijection
\[
I_C(x,y)\longrightarrow I_{C'}(f(x),f(y)).
\]
The map $f$ preserves links and sends each future or past shadow to the corresponding shadow in $C'$. It also preserves shadow cardinalities and opposite direction degrees. The unique degree one vertex maps to the center of the image shadow.
\end{proof}

\subsection{Reconstruction of spatial edges}

For $a\in A$, define its contribution on the upper layer by
\[
\mathcal E_B(a)=
\begin{cases}
\{\{u,v\}\},
& F_B(a)=\{u,v\},\\[4pt]
\{\{c(F_B(a)),b\}:b\in F_B(a)\setminus\{c(F_B(a))\}\},
& \text{if }F_B(a)\text{ is controlled},\\[4pt]
\varnothing,
& \text{otherwise}.
\end{cases}
\]
For $b\in B$, define the contribution on the lower layer by
\[
\mathcal E_A(b)=
\begin{cases}
\{\{u,v\}\},
& P_A(b)=\{u,v\},\\[4pt]
\{\{c(P_A(b)),a\}:a\in P_A(b)\setminus\{c(P_A(b))\}\},
& \text{if }P_A(b)\text{ is controlled},\\[4pt]
\varnothing,
& \text{otherwise}.
\end{cases}
\]
Taking the union over the opposite layer gives the reconstructed boundary edge sets
\[
E_B^{\mathrm{rec}}(C)=\bigcup_{a\in A}\mathcal E_B(a),
\qquad
E_A^{\mathrm{rec}}(C)=\bigcup_{b\in B}\mathcal E_A(b).
\]
These are sets of unordered pairs, with repeated detections counted once.

\begin{figure}[H]
\centering
\includegraphics[width=\linewidth]{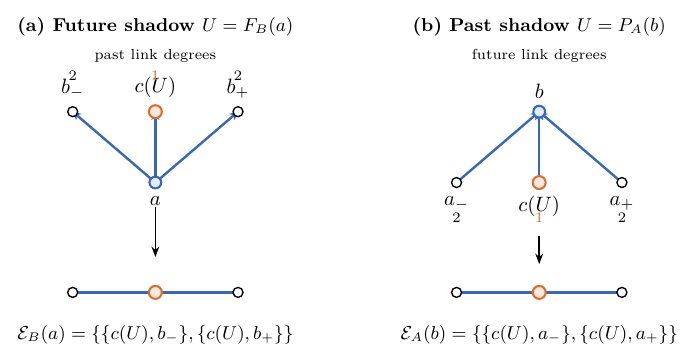}
\caption{\textit{Controlled three element shadow reconstruction.} For a controlled future shadow $U=F_B(a)$, the past link degrees are $(2,1,2)$; for a controlled past shadow $U=P_A(b)$, the future link degrees have the same pattern. The degrees count all links to the opposite layer, including links to vertices omitted from the drawing. The unique vertex $c(U)$ of degree one is the center of the reconstructed path and is joined to both endpoints.}
\label{fig:controlled-shadow-rule}
\end{figure}

\subsection{Face reconstruction}

\begin{definition}[Reconstructed faces]
For a two layer causal set $C$ with lower layer $A$ and upper layer $B$, define
\[
\mathcal T_{1,2}^{\mathrm{rec}}(C)
=
\left\{
\{a,b,b'\}:
\begin{array}{l}
 a\in A,\ \{b,b'\}\in E_B^{\mathrm{rec}}(C),\\
 a\linkprec b,\ a\linkprec b'
\end{array}
\right\},
\]
and
\[
\mathcal T_{2,1}^{\mathrm{rec}}(C)
=
\left\{
\{a,a',b\}:
\begin{array}{l}
 \{a,a'\}\in E_A^{\mathrm{rec}}(C),\ b\in B,\\
 a\linkprec b,\ a'\linkprec b
\end{array}
\right\}.
\]
Set
\[
\mathcal T^{\mathrm{rec}}(C)
=
\mathcal T_{1,2}^{\mathrm{rec}}(C)
\cup
\mathcal T_{2,1}^{\mathrm{rec}}(C).
\]
\end{definition}

\subsection{Elementary reconstruction}

\begin{definition}[Elementary reconstruction map]
Let $C$ be a finite causal set with exactly two nonempty height layers, written $A=\tau_C^{-1}(0)=\Min(C)$ and $B=\tau_C^{-1}(1)$. The complex $\Rel(C)$ has:
\begin{enumerate}[label=(\roman*)]
\item vertex set $C$ and layer map $\lambda=0$ on $A$, $\lambda=1$ on $B$;
\item directed causal edges $a\to b$ for all links $a\linkprec b$ with $a\in A$ and $b\in B$;
\item spatial edge sets $E_A^{\mathrm{rec}}(C)$ and $E_B^{\mathrm{rec}}(C)$;
\item triangular face set $\mathcal T^{\mathrm{rec}}(C)$.
\end{enumerate}
\end{definition}

\begin{lemma}[Boundary edge reconstruction]
Let $S$ be an elementary strip with boundary vertex sets $A$ and $B$. Then
\[
E_A^{\mathrm{rec}}(\Pi(S))=E_A(S),
\qquad
E_B^{\mathrm{rec}}(\Pi(S))=E_B(S).
\]
\end{lemma}

\begin{proof}
Write $C=\Pi(S)$.

For $S_{m,m}$,
\[
F_B(a_i)=\{b_i,b_{i+1}\},
\qquad i=1,\ldots,m,
\]
so the future shadows produce every edge of the upper cycle. Similarly,
\[
P_A(b_{i+1})=\{a_i,a_{i+1}\},
\qquad i=1,\ldots,m,
\]
produces every edge of the lower cycle and exhausts the contributions.

For $S_{m,m+1}$, the ordinary future shadows are
\[
F_B(a_i)=\{b_i,b_{i+1}\},
\qquad i=2,\ldots,m.
\]
The exceptional shadow
\[
F_B(a_1)=\{b_{m+1},b_1,b_2\}
\]
is controlled with center $b_1$, and hence contributes
\[
\{\{b_{m+1},b_1\},\{b_1,b_2\}\}.
\]
Together these contributions form the upper cycle. The lower boundary follows from
\[
P_A(b_j)=\{a_{j-1},a_j\}
\quad (j=2,\ldots,m),
\qquad
P_A(b_{m+1})=\{a_m,a_1\}.
\]
The singleton shadow $P_A(b_1)=\{a_1\}$ contributes the empty edge set.

For $S_{m+1,m}$, the controlled past shadow
\[
P_A(b_1)=\{a_{m+1},a_1,a_2\}
\]
has center $a_1$. The controlled triple contributes the two lower edges incident to $a_1$. The remaining past shadows are
\[
P_A(b_j)=\{a_j,a_{j+1}\},
\qquad j=2,\ldots,m,
\]
and complete the lower cycle. On the upper boundary,
\[
F_B(a_j)=\{b_{j-1},b_j\}
\quad (j=2,\ldots,m),
\qquad
F_B(a_{m+1})=\{b_m,b_1\},
\]
recover the upper cycle. The singleton $F_B(a_1)=\{b_1\}$ contributes the empty edge set.
\end{proof}

\begin{lemma}[Face reconstruction]
For every elementary strip $S$,
\[
\mathcal T^{\mathrm{rec}}(\Pi(S))=\mathcal T(S).
\]
\end{lemma}

\begin{proof}
The boundary edge lemma gives the exact spatial cycles, and locality on adjacent layers gives the exact directed causal edges.

In $S_{m,m}$, the linked upper pair of $a_i$ is $\{b_i,b_{i+1}\}$, which yields
\[
\{a_i,b_i,b_{i+1}\}.
\]
The linked lower pair of $b_{i+1}$ is $\{a_i,a_{i+1}\}$, which yields
\[
\{a_i,a_{i+1},b_{i+1}\}.
\]
Running through the cyclic indices gives precisely the neutral face set.

In $S_{m,m+1}$, each $a_i$ with $i=2,\ldots,m$ yields $\{a_i,b_i,b_{i+1}\}$. The two reconstructed edges inside $F_B(a_1)$ yield
\[
\{a_1,b_1,b_2\},
\qquad
\{a_1,b_{m+1},b_1\}.
\]
The endpoint pair $\{b_{m+1},b_2\}$ is absent from the upper edge set, leaving exactly these two exceptional faces. The lower pairs
\[
P_A(b_{i+1})=\{a_i,a_{i+1}\},
\qquad i=1,\ldots,m,
\]
produce the stated $(2,1)$-faces, with the cyclic case $i=m$ supplied by $b_{m+1}$.

In $S_{m+1,m}$, the future shadows with two elements give the listed $(1,2)$-faces. The controlled past shadow of $b_1$ contributes
\[
\{a_1,a_2,b_1\},
\qquad
\{a_{m+1},a_1,b_1\}.
\]
The remaining shadows $P_A(b_j)=\{a_j,a_{j+1}\}$ give the other $(2,1)$-faces. The lower edge set excludes $\{a_{m+1},a_2\}$, so the exceptional region contains exactly the two displayed faces.
\end{proof}

\begin{theorem}[Elementary reconstruction]
\label{thm:elementary}
For every elementary strip $S$,
\[
\Rel(\Pi(S))\cong S.
\]
With the original vertex labels, the identity map is the isomorphism.
\end{theorem}

\begin{proof}
The minimal elements of $\Pi(S)$ are the lower boundary, and the remaining vertices are the upper boundary. Locality on adjacent layers recovers the directed causal edges. The previous lemmas recover both spatial cycles and every face. Thus the identity map is a layered causal simplicial isomorphism from $\Rel(\Pi(S))$ to $S$.
\end{proof}

\begin{figure}[H]
\centering
\includegraphics[width=\linewidth]{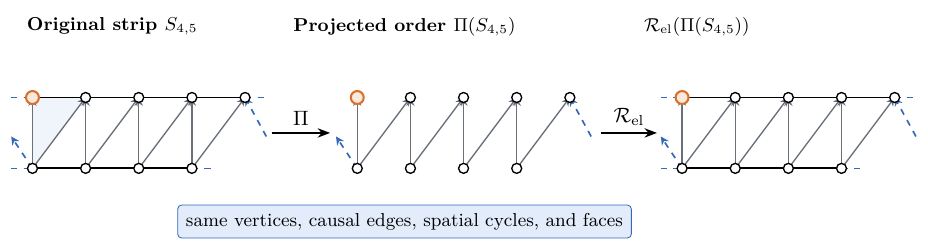}
\caption{\textit{Elementary projection and reconstruction for the expansion strip $S_{4,5}$.} Projection $\Pi$ retains the vertex set and causal order while discarding the explicit spatial edges and triangular faces. The map $\mathcal R_{\mathrm{el}}$ recovers the two layers, all directed causal edges, both spatial cycles, and the complete triangular face set, so $\mathcal R_{\mathrm{el}}(\Pi(S_{4,5}))\cong S_{4,5}$.}
\label{fig:elementary-projection-reconstruction}
\end{figure}

\section{Boundary compatible stacks}
\label{sec:stacks}

\begin{definition}[Boundary compatible stack]
Let $N\geq1$, and let $S_0,\ldots,S_{N-1}$ be pairwise disjoint elementary strips. For $n=1,\ldots,N-1$, choose a simplicial isomorphism of cycle graphs
\[
g_n:\partial_+S_{n-1}\longrightarrow\partial_-S_n.
\]
The quotient
\[
K=S_0\cup_{g_1}S_1\cup_{g_2}\cdots\cup_{g_{N-1}}S_{N-1}
\]
is a boundary compatible stack. Its spatial layers are the lower boundary of $S_0$, the identified intermediate boundaries, and the upper boundary of $S_{N-1}$; denote them by
\[
A_0,A_1,\ldots,A_N.
\]
The spatial volume profile is
\[
\mathbf m=(m_0,\ldots,m_N),
\qquad
m_n=|A_n|.
\]
We use \emph{spatial volume} for the slice cardinality $m_n$; in $1+1$ dimensions it is the discrete spatial length. Let $\Kadm$ be the class of all boundary compatible stacks.
\end{definition}

A stack with $N$ strips has $N+1$ spatial layers, and its elementary moves satisfy
\[
|m_{n+1}-m_n|\leq1.
\]

\begin{lemma}[Compatibility of boundary edge sets]
Let $g_n:V(\partial_+S_{n-1})\to V(\partial_-S_n)$ be a boundary bijection, and let $A_n$ be the vertex set obtained after identification by $g_n$. Transport the two boundary edge sets to $A_n$, obtaining
\[
E_n^-,E_n^+\subseteq\binom{A_n}{2},
\qquad
\binom{A_n}{2}=\{\{x,y\}\subseteq A_n:x\neq y\}.
\]
The bijection $g_n$ is a simplicial isomorphism of the boundary cycles exactly when
\[
E_n^-=E_n^+.
\]
\end{lemma}

\begin{proof}
A boundary bijection is a simplicial isomorphism precisely when it carries the edge set of the upper cycle onto the edge set of the lower cycle. Transport to the quotient vertex set $A_n$ expresses this condition as $E_n^-=E_n^+$.
\end{proof}

\begin{theorem}[Topology of a stack]
For every $K\in\Kadm$,
\[
|K|\cong S^1\times[0,N].
\]
\end{theorem}

\begin{proof}
The claim follows by induction on the number of strips. One elementary strip has realization $S^1\times[0,1]$. Assume that the first $k$ strips have been glued to form $S^1\times[0,k]$, with upper boundary $S^1\times\{k\}$. Identify the next strip with $S^1\times[k,k+1]$.

Under these coordinates, the boundary attachment is a homeomorphism $h:S^1\to S^1$. Reparameterize the new annulus by
\[
H:S^1\times[k,k+1]\longrightarrow S^1\times[k,k+1],
\qquad
H(w,t)=(h^{-1}(w),t).
\]
The lower boundary is then attached by the identity map. The resulting union is $S^1\times[0,k+1]$. Iteration gives the stated cylinder.
\end{proof}

\begin{figure}[H]
\centering
\includegraphics[width=\linewidth]{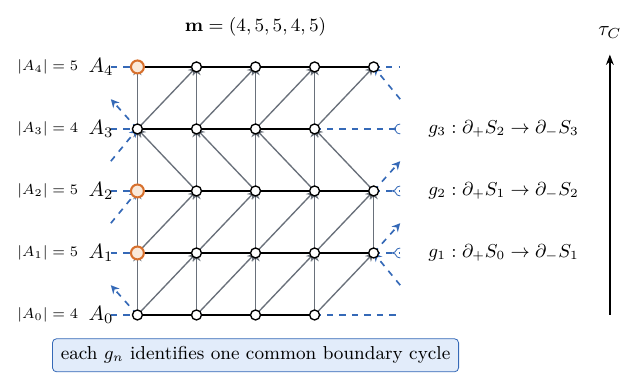}
\caption{\textit{Boundary compatible stack with variable spatial volume.} The stack has profile $\mathbf m=(4,5,5,4,5)$, where $|A_n|=m_n$. Successive layers are joined by neutral, one vertex expansion, or one vertex contraction strips. Each boundary map $g_n:\partial_+S_{n-1}\to\partial_-S_n$ is a simplicial isomorphism, so the two strips incident on an interior layer induce the same spatial cycle. Orange vertices mark the inserted or contraction centers, and the vertical direction is increasing causal set height.}
\label{fig:compatible-stack}
\end{figure}

\begin{figure}[H]
\centering
\includegraphics[width=0.66\linewidth]{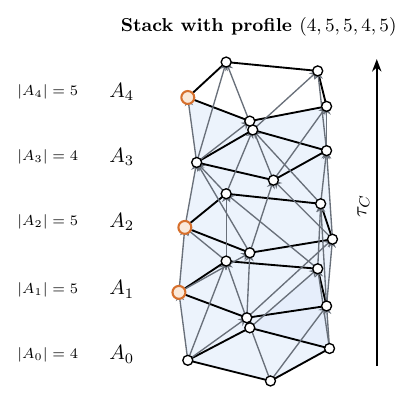}
\caption{\textit{A view of the stack in Figure~\ref{fig:compatible-stack}.} The cycles have profile $(4,5,5,4,5)$, and all 37 directed interslice edges are shown. Blue shading marks selected faces. Orange vertices identify the expansion and contraction centers. The vertical direction follows the layer index. Plot coordinates serve to display the complex; discrete spatial volume is the layer cardinality $m_n=|A_n|$.}
\label{fig:stack-3d}
\end{figure}

\section{Projection and global reconstruction}
\label{sec:global}

\begin{definition}[Projected image class]
Let $\Cadm$ be the class of finite causal sets order isomorphic to $\Pi(K)$ for some $K\in\Kadm$.
\end{definition}

\begin{lemma}[Links in a projected stack]
\label{lem:stack-links}
Let $K\in\Kadm$ have layers $A_0,\ldots,A_N$. If $x\in A_i$, $y\in A_j$, and $x\linkprec y$ in $\Pi(K)$, then $j=i+1$. For $x\in A_n$ and $y\in A_{n+1}$,
\[
x\prec_K y
\quad\Longleftrightarrow\quad
x\linkprec y
\quad\Longleftrightarrow\quad
x\to y
\text{ is a directed causal edge of }K.
\]
\end{lemma}

\begin{proof}
Every directed causal edge raises the layer index by one. If $j\geq i+2$, any path from $A_i$ to $A_j$ passes through an intermediate layer, so the open interval between its endpoints is nonempty and the relation is not a link. Between adjacent layers, any directed path has exactly one edge. This proves the stated equivalences.
\end{proof}

\begin{lemma}[Layer recovery]
\label{lem:layer-recovery}
For $C\in\Cadm$, the height decomposition
\[
A_n=\{x\in C:\tau_C(x)=n\}
\]
recovers the spatial layers.
\end{lemma}

\begin{proof}
Choose $K\in\Kadm$ and an order isomorphism $f:\Pi(K)\to C$. Denote the spatial layers of $K$ by $\widetilde A_0,\ldots,\widetilde A_N$. In $\Pi(K)$, the minimal elements are exactly $\widetilde A_0$, and every vertex in $\widetilde A_n$ with $n>0$ has a predecessor in $\widetilde A_{n-1}$.

Every link raises the layer index by one, so a link chain from $\widetilde A_0$ to a vertex of $\widetilde A_n$ has length at most $n$. Following one linked predecessor at each step gives a link chain of length $n$. Hence $\tau_{\Pi(K)}(x)=n$ precisely on $\widetilde A_n$.

The order isomorphism $f$ preserves minimal elements, links, and link chain lengths, giving
\[
A_n=\tau_C^{-1}(n)=f(\widetilde A_n),
\]
so $A_n$ is the corresponding layer in $C$.
\end{proof}

\begin{lemma}[Adjacent induced suborders]
Let $K\in\Kadm$, and let $S_n$ be the elementary strip between $A_n$ and $A_{n+1}$. Then
\[
\Pi(K)\big|_{A_n\cup A_{n+1}}=\Pi(S_n).
\]
\end{lemma}

\begin{proof}
Both causal sets have vertex set $A_n\cup A_{n+1}$, and each layer is an antichain. By Lemma~\ref{lem:stack-links}, every relation between the two layers is exactly one directed causal edge of $S_n$. Hence the induced order is $\Pi(S_n)$.
\end{proof}

\begin{definition}[Global reconstruction]
Let $C\in\Cadm$ have height layers $A_0,\ldots,A_N$. For each adjacent pair, form the induced two layer causal set
\[
C_n=C\big|_{A_n\cup A_{n+1}},
\qquad n=0,\ldots,N-1,
\]
and reconstruct the elementary complex $\Rel(C_n)$. Define $\R(C)$ by gluing these elementary reconstructions along their common layers. Its vertex set is $C$, with layer map
\[
\lambda_C(x)=n
\qquad
\text{for }x\in A_n.
\]
Its spatial edges, directed causal edges, and triangular faces are the unions of the corresponding data in the complexes $\Rel(C_n)$. If both strips incident on an interior layer recover the same spatial edge, that edge appears once.
\end{definition}

\begin{theorem}[Reconstruction of a stack]
\label{thm:global}
For every $K\in\Kadm$,
\[
\R(\Pi(K))\cong K.
\]
With the original vertex labels, the identity map is the isomorphism.
\end{theorem}

\begin{proof}
Let $S_n$ be the elementary strip between $A_n$ and $A_{n+1}$. Layer recovery identifies all spatial slices, and the lemma on adjacent induced suborders gives
\[
\Pi(K)\big|_{A_n\cup A_{n+1}}=\Pi(S_n).
\]
Theorem~\ref{thm:elementary} recovers $S_n$ on this vertex set.

Each directed causal edge and each face belongs to one strip. On an interior layer, the neighboring strips induce the same boundary cycle, so their reconstructed spatial edges agree. The union recovers all vertices, layers, edges, and faces of $K$.
\end{proof}

\section{Isomorphism invariance and injectivity}

\begin{lemma}[Projection and layered isomorphisms]
A layered causal simplicial isomorphism $\varphi:K\to K'$ induces an order isomorphism
\[
\Pi(K)\cong_{\mathrm{ord}}\Pi(K').
\]
\end{lemma}

\begin{proof}
The map $\varphi$ preserves directed causal edges and hence carries future directed paths in $K$ to future directed paths in $K'$. Applying the same argument to $\varphi^{-1}$ gives
\[
x\prec_K y
\quad\Longleftrightarrow\quad
\varphi(x)\prec_{K'}\varphi(y).
\]
\end{proof}

\begin{lemma}[Reconstruction and order isomorphisms]
Let $f:C\to C'$ be an order isomorphism between causal sets in $\Cadm$. Then $f$ induces a layered causal simplicial isomorphism
\[
\R(C)\cong\R(C').
\]
\end{lemma}

\begin{proof}
The map $f$ preserves minimal elements, links, and link chain lengths, so it sends each height layer of $C$ to the corresponding layer of $C'$. On adjacent layers it preserves the immediate shadows, their cardinalities, and their controlled centers, so it preserves the reconstructed spatial edges. Because it also preserves links, it preserves the incidence conditions used to reconstruct the faces. Hence $f$ gives a layered causal simplicial isomorphism $\R(C)\cong\R(C')$.
\end{proof}

\begin{corollary}[Injectivity on isomorphism classes]
Let $K_1,K_2\in\Kadm$. An order isomorphism
\[
\Pi(K_1)\cong_{\mathrm{ord}}\Pi(K_2)
\]
implies
\[
K_1\cong K_2.
\]
\end{corollary}

\begin{proof}
Reconstruction invariance and Theorem~\ref{thm:global} give
\[
K_1
\cong
\R(\Pi(K_1))
\cong
\R(\Pi(K_2))
\cong
K_2.
\]
\end{proof}

\begin{remark}
For $C\in\Cadm$, choose $K\in\Kadm$ with $C\cong_{\mathrm{ord}}\Pi(K)$. Reconstruction invariance and Theorem~\ref{thm:global} give
\[
\R(C)\cong K.
\]
In particular, $\R(C)$ belongs to $\Kadm$, and $\Pi(\R(C))\cong_{\mathrm{ord}}C$. Projection and reconstruction thus induce inverse maps between the isomorphism classes in $\Kadm$ and $\Cadm$.
\end{remark}

\section{Distinguished spatial volume profiles}
\label{sec:profiles}

\subsection{Fixed spatial volume}

Let $K_{m,N}$ be the canonical stack of $N$ neutral strips $S_{m,m}$ joined by identity boundary maps.

\begin{corollary}[Fixed volume cylinders]
For every $m\geq3$ and $N\geq1$,
\[
\R(\Pi(K_{m,N}))\cong K_{m,N}.
\]
The same statement holds for any boundary compatible stack with constant profile.
\end{corollary}

\begin{proof}
Every strip in a stack with constant profile is neutral. The result follows from Theorem~\ref{thm:global}.
\end{proof}

\subsection{Monotone growth}

A weakly increasing profile with
\[
m_{n+1}-m_n\in\{0,1\}
\]
uses neutral and expansion strips. Every boundary compatible stack with this profile belongs to $\Kadm$.

\begin{corollary}[Growth by one vertex per slice]
Let $K\in\Kadm$ have profile
\[
m_n=m_0+n,
\qquad n=0,\ldots,N.
\]
Then every strip is an expansion strip,
\[
\R(\Pi(K))\cong K,
\]
and
\[
|V(K)|=|\Esp(K)|
=(N+1)m_0+\frac{N(N+1)}{2},
\]
\[
|\Ecaus(K)|=|\mathcal T(K)|
=N(2m_0+N).
\]
\end{corollary}

\begin{proof}
The reconstruction statement follows from Theorem~\ref{thm:global}. Summing the layer sizes gives
\[
|V(K)|=|\Esp(K)|
=\sum_{n=0}^{N}(m_0+n)
=(N+1)m_0+\frac{N(N+1)}{2}.
\]
The strip from $A_n$ to $A_{n+1}$ contains
\[
m_n+m_{n+1}=2m_0+2n+1
\]
causal edges and the same number of faces. Hence
\[
|\Ecaus(K)|=|\mathcal T(K)|
=\sum_{n=0}^{N-1}(2m_0+2n+1)
=N(2m_0+N).
\]
\end{proof}

Here growth by one vertex refers to the increment $m_{n+1}-m_n$ in spatial cardinality. The new layer contributes $m_{n+1}$ vertices to the full stack. A metric interpretation would also specify the proper time between consecutive layers.

\section{Simplex counts and order invariants}

\begin{proposition}[Counting data]
Let $K\in\Kadm$ have profile $\mathbf m=(m_0,\ldots,m_N)$. Then
\[
|V(K)|=|\Esp(K)|=\sum_{n=0}^{N}m_n,
\]
\[
|\Ecaus(K)|=|\mathcal T(K)|
=\sum_{n=0}^{N-1}(m_n+m_{n+1}).
\]
Consequently,
\[
\chi(K)=0,
\qquad
\partial|K|\cong S^1\sqcup S^1.
\]
\end{proposition}

\begin{proof}
Each layer appears once in the quotient and contributes $m_n$ vertices. Since $A_n$ is a cycle, it also contributes $m_n$ spatial edges. An elementary strip with boundary sizes $p$ and $q$ has $p+q$ directed causal edges and $p+q$ faces. Summing over adjacent layer pairs gives the formulas. The spatial and causal edge sets are disjoint, and substituting the formulas into the Euler characteristic gives zero. The boundary consists of the first and last spatial cycles.
\end{proof}

\begin{table}[H]
\centering
\renewcommand{\arraystretch}{1.2}
\begin{tabular}{p{0.43\textwidth}p{0.45\textwidth}}
\toprule
\textbf{Causal set data} & \textbf{Reconstructed simplicial data}\\
\midrule
causal set element & vertex\\
link $x\linkprec y$ & directed causal edge\\
height layer $\tau_C^{-1}(n)$ & spatial slice $A_n$\\
$|A_n|=m_n$ & discrete spatial volume\\
two element immediate shadow & spatial edge\\
controlled three element shadow & two edge spatial path\\
spatial edge plus two incident links & triangular face\\
profile $(m_0,\ldots,m_N)$ & spatial volume history\\
\bottomrule
\end{tabular}
\caption{Order and simplicial data on the image class $\Cadm$.}
\label{tab:dictionary}
\end{table}

\section{Structural conditions and counterexamples}

The reconstruction uses three properties of the canonical strips: the shadows cover each boundary cycle, the degree data identify every exceptional center, and the cycles reconstructed from adjacent strips agree. The following examples separate these requirements.

\subsection{Incomplete shadow coverage}

Let $A=\{a_1,a_2,a_3,a_4\}$ and $B=\{b_1,b_2\}$. Give the two layer causal set the links
\[
a_1\linkprec b_1,
\quad
a_2\linkprec b_1,
\quad
a_2\linkprec b_2,
\quad
a_3\linkprec b_2.
\]
Then
\[
P_A(b_1)=\{a_1,a_2\},
\qquad
P_A(b_2)=\{a_2,a_3\}.
\]
The vertex $a_4$ is absent from every immediate past shadow. Reconstruction yields the path $a_1-a_2-a_3$ together with the isolated vertex $a_4$, which violates the cycle condition.

\subsection{A symmetric three element shadow}

Let $A=\{a\}$ and $B=\{b_1,b_2,b_3\}$, with $a\linkprec b_i$ for all $i$. The future shadow $F_B(a)=B$ has three vertices, each of immediate past degree one. The same order admits three possible path edge sets, according to the choice of center:
\[
\{\{b_1,b_2\},\{b_1,b_3\}\},
\quad
\{\{b_1,b_2\},\{b_2,b_3\}\},
\quad
\{\{b_1,b_3\},\{b_2,b_3\}\}.
\]
These three labelled paths are isomorphic. The obstruction is to choosing a center from the order in a way that respects all order automorphisms. Every permutation of $B$ extends to an automorphism fixing $a$, so the three vertices are indistinguishable by order invariant data. In a controlled shadow, the unique vertex of degree one supplies the required invariant choice.

\subsection{Incompatible interior cycles}

Let an interior layer have vertex set $A=\{1,2,3,4\}$. Suppose the strip below induces
\[
E^- =\{\{1,2\},\{2,3\},\{3,4\},\{4,1\}\},
\]
and the strip above induces
\[
E^+ =\{\{1,3\},\{3,2\},\{2,4\},\{4,1\}\}.
\]
Each set is a cycle of length four. Their union contains all six unordered pairs, giving the complete graph $K_4$. The middle layer then has degree three at every vertex. A simplicial boundary map prevents this mismatch.

\section{Extensions}
\label{sec:outlook}

The first extension is to a larger class of strips. Changing the spatial volume by several vertices can produce shadows with more than three elements. A reconstruction would then need sufficient order data to determine the edges within each shadow and compatibility conditions for overlapping shadows. Even at fixed boundary cardinality, additional incidence patterns enlarge the local problem.

A dynamical comparison requires a choice of weights on the reconstructed histories. One can then ask how their sums relate to CDT transfer matrices~\cite{AmbjornLoll1998,Loll2020} or to a causal set action such as that of Benincasa and Dowker~\cite{BenincasaDowker2010}. These choices require a separate physical analysis. The foliation could also be reconsidered in the setting of locally causal triangulations~\cite{JordanLoll2013}.

For CDT in $2+1$ or $3+1$ dimensions, spatial slices are triangulated surfaces or three-manifolds~\cite{Loll2020}. Recovering a slice then entails reconstructing its higher dimensional simplices as well as its edge graph. Antichain shadows and their associated nerves provide relevant topological information~\cite{MajorRideoutSurya2007,MajorRideoutSurya2009}. An extension of the present theorem would require conditions under which the order fixes the individual simplices and their gluing.

\section{Conclusion}

The causal order determines the full simplicial structure of the cylinders considered here. For the prescribed neutral, expansion, and contraction strips joined along matching boundary cycles, the construction recovers the spatial slices, all edges, and every triangular face.

At a volume change, causal link counts identify the center of the spatial path and determine its two edges. The reconstructed strips agree on shared boundaries, giving $\R(\Pi(K))\cong K$ for every $K\in\Kadm$. The construction respects order isomorphisms, so the result is independent of vertex labels. The next questions concern more general strips and the metric data and dynamical weights needed for a physical comparison.

\section*{AI disclosure}
\addcontentsline{toc}{section}{AI disclosure}

ChatGPT (OpenAI) was used to assist with the preparation of diagrams, editorial revisions for clarity and readability, verification of human calculated mathematical derivations, and LaTeX typesetting. The authors reviewed the AI-assisted material and take full responsibility for the accuracy and content of the manuscript.

\clearpage
{\small
\bibliographystyle{unsrtnat}
\bibliography{references}
}

\end{document}